\documentclass[unnumsec,webpdf,contemporary,large,numbered]{variant-preprint}
\usepackage{booktabs,tabularx,colortbl,placeins}
\usepackage[nameinlink,noabbrev,capitalise]{cleveref}
\usepackage{balance,refcount}
\makeatletter
\@numbibtrue
\newcommand{\bibBalanceLastPage}{%
  \ifnum\value{page}=\getpagerefnumber{bib:last-page}\relax
    \if@firstcolumn
      \balance
      \RemoveFromHook{cmd/bibitem/before}[bib-balance]%
    \fi
  \fi}
\ifdefined\XeTeXversion
  \edef\bibpagewidth{\strip@pt\dimexpr0.99626401\paperwidth\relax}
  \edef\bibpageheight{\strip@pt\dimexpr0.99626401\paperheight\relax}
  \def\shipout@PageObjects{}
  \let\rest@dvi@pages\shipout@PageObjects
\fi
\makeatother
\setcitestyle{numbers,square}
\newcommand{\societylogo}{}
\newcommand{\spr}{\rho}
\newcolumntype{Y}{>{\raggedleft\arraybackslash}X}
\definecolor{ourrow}{RGB}{228,244,242}
\newcommand{\rowours}{\rowcolor{ourrow}}
\newcommand{\tabstyle}{\footnotesize}
\newcommand{\alttext}[1]{\par\vspace{3pt}{\footnotesize\raggedright\textit{Alt text:} #1\par}}
\usepackage{bib-layout}
\hypersetup{pdftitle={Recovering variant-effect signals beyond protein language model likelihood},
  pdfauthor={Hongyi Gao, Chuancheng Shi, Wenze Ding, Yanli Li, Xiaochen Liu, Jingjing You, Ken-Tye Yong, Kun Hu, Zhiyong Wang}}
\begin{document}
\journaltitle{Preprint}
\firstpage{1}
\title[Variant-effect signals beyond PLM likelihood]{Recovering variant-effect signals beyond~protein~language~model~likelihood}
\author[1]{Hongyi Gao\ORCID{0009-0007-4722-1192}}
\author[2]{Chuancheng Shi\ORCID{0009-0002-2278-2341}}
\author[3]{Wenze Ding\ORCID{0000-0003-0940-2885}}
\author[2]{Yanli Li\ORCID{0000-0001-9842-2209}}
\author[4]{Xiaochen Liu\ORCID{0000-0002-3516-9426}}
\author[5,6]{Jingjing You\ORCID{0000-0002-2461-0140}}
\author[4]{Ken-Tye Yong\ORCID{0000-0001-7936-2941}}
\author[7]{Kun Hu\ORCID{0000-0002-6891-8059}}
\author[2,$\ast$]{Zhiyong Wang\ORCID{0000-0002-8043-0312}}
\address[1]{\orgdiv{School of Aerospace, Mechanical and Mechatronic Engineering}, \orgname{The University of Sydney}, \orgaddress{\state{NSW}, \country{Australia}}}
\address[2]{\orgdiv{School of Computer Science}, \orgname{The University of Sydney}, \orgaddress{\state{NSW}, \country{Australia}}}
\address[3]{\orgdiv{School of Life and Environmental Sciences}, \orgname{The University of Sydney}, \orgaddress{\state{NSW}, \country{Australia}}}
\address[4]{\orgdiv{School of Biomedical Engineering, Faculty of Engineering}, \orgname{The University of Sydney}, \orgaddress{\state{NSW}, \country{Australia}}}
\address[5]{\orgdiv{School of Medical Sciences}, \orgname{The University of Sydney}, \orgaddress{\state{NSW}, \country{Australia}}}
\address[6]{\orgdiv{Sydney Biomanufacturing Center}, \orgname{The University of Sydney}, \orgaddress{\state{NSW}, \country{Australia}}}
\address[7]{\orgdiv{School of Science}, \orgname{Edith Cowan University}, \orgaddress{\state{WA}, \country{Australia}}}
\corresp[$\ast$]{Correspondence to Zhiyong Wang. Email \href{mailto:zhiyong.wang@sydney.edu.au}{zhiyong.wang@sydney.edu.au}}
\abstract{Protein language models (PLMs) estimate amino acid probabilities from sequence context. For variant effect prediction (VEP), likelihood scores compare the probabilities of mutant and wild-type residues. However, these scores sometimes can correlate poorly with experimentally measured variant effects. Thus, we developed a calibrated readout that ranks variants using the hidden states of the same models without updating their weights. For each assay, we use measurements from reference variants to select hidden coordinates and align their signs. We score each held-out variant by averaging the standardized, sign-aligned responses. Of 67 settings pairing a model with an assay or benchmark split, we retrospectively identified 29 with weak correlations between likelihood and measured effects. With all reference labels, mean signed Spearman correlation increased from 0.023 for zero-shot likelihood to 0.355 for our method across 13 ESM2 settings and from 0.218 to 0.333 across 16 ProSST settings. On a separate eight-assay panel, the readout also improved mean correlation for ESMC, CARP and VESM. Matched controls showed that coordinate selection and sign alignment both contributed to these gains. Across the FLIP2 splits, likelihood retained a higher mean correlation at every label budget. When likelihood ranks variants poorly, frozen representations can still contain information about the measured property.\\
\textbf{Availability:} Evaluation and statistical analysis code is available at \href{https://doi.org/10.5281/zenodo.25038107}{https://doi.org/10.5281/zenodo.25038107}.}
\keywords{protein language models, variant-effect prediction, frozen representations, assay-conditioned readouts, deep mutational scanning}
\linespread{0.94}
\maketitle
\linespread{1}
\fontsize{8.5bp}{11.6bp}\selectfont
\flushbottom
\setlength{\parskip}{0pt plus 1pt}

\section{Introduction}
\label{sec:introduction}
A single amino acid substitution can alter protein stability, activity or binding. Predicting these effects is important for clinical variant interpretation and protein engineering~\citep{frazer2021eve,cheng2023alphamissense,brandes2023esm1b}. Deep mutational scanning measures the effects of thousands of variants in parallel~\citep{notin2023proteingym,tsuboyama2023megascale}. Even in extensively studied proteins, many variants remain unmeasured. A practical question is how to use the available measurements to rank those variants.

\begin{figure}[t]
\centering
\includegraphics[width=3.3125in]{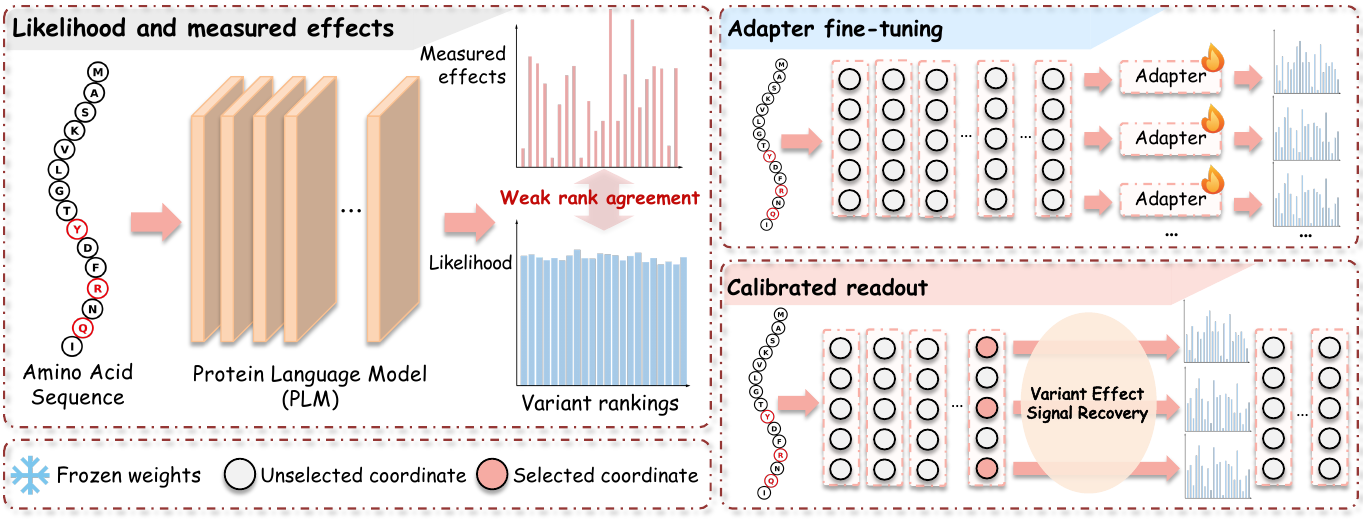}
\caption{\textbf{Two ways to use assay labels with a protein language model.} Likelihood scores can rank variants poorly even when measured effects differ substantially (left). Adapter fine-tuning updates task-specific parameters (upper right). Our readout uses labels to select hidden coordinates and align their signs while keeping model weights fixed (lower right).}
\label{fig:f1}
\alttext{At left, a frozen model assigns similar likelihood scores to variants with different measured effects. At right, one path adds trainable adapters and the other combines responses from selected coordinates in the frozen model.}
\end{figure}

Protein language models (PLMs) score amino acid sequences and substitutions. Likelihood-based scores require no labels from the assay being predicted~\citep{rives2021esm1b,meier2021esm1v,lin2023esm2}. A sequence that a PLM considers plausible, however, may rank poorly for a particular experimental property. Agreement between likelihood and measured effects varies across proteins, assays and evaluation splits~\citep{notin2023proteingym,rao2019tape,dallago2021flip,didi2026flip2}. When agreement is weak, do the same model's hidden representations still contain information about the property of interest (\cref{fig:f1})?

\begin{figure*}[t]
\centering
\includegraphics[width=6.86in]{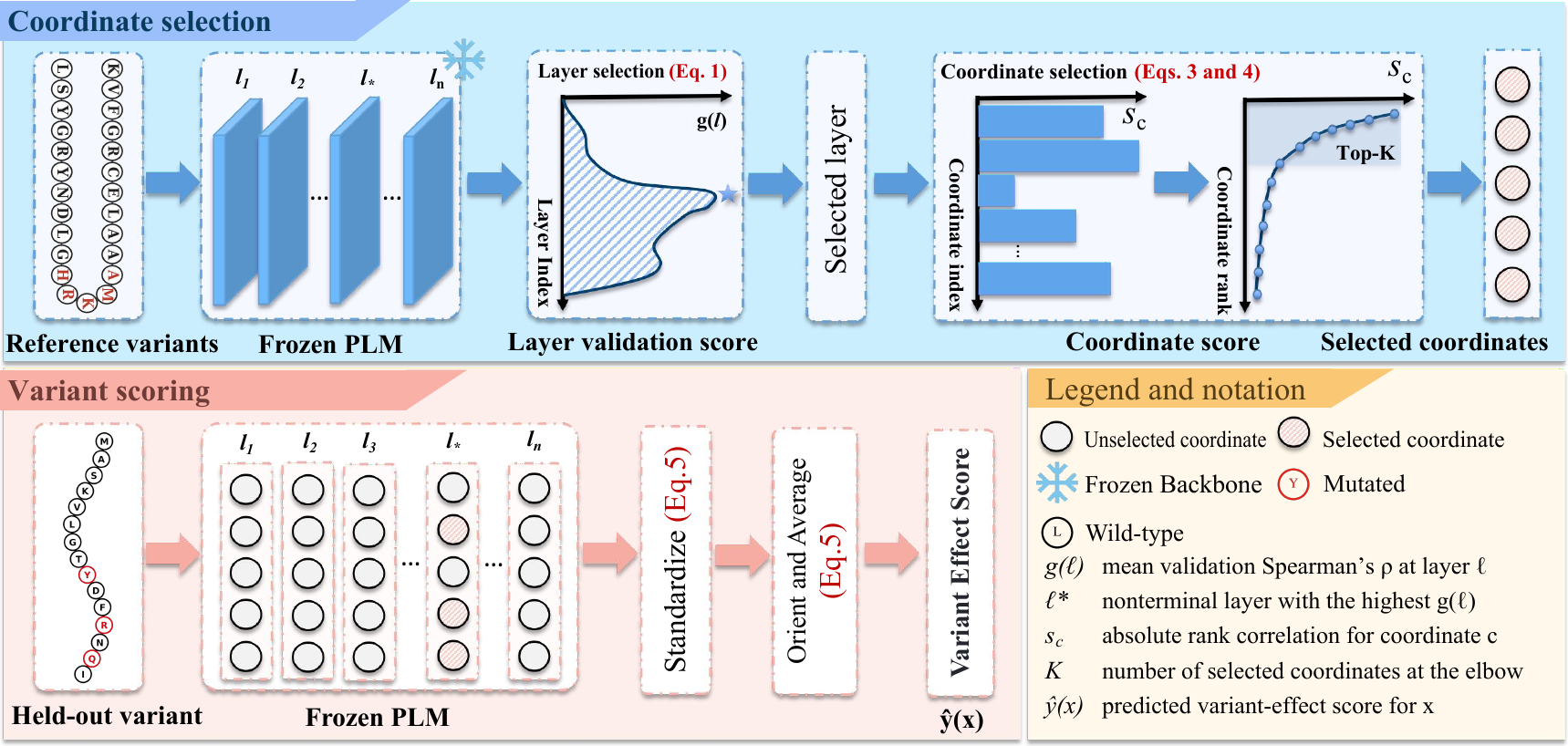}
\caption{\textbf{How we select and combine hidden coordinates.} We select one layer per frozen backbone using training data. For each assay, we rank coordinates by their agreement with the reference measurements and select a subset at the elbow of the ranked scores. For each held-out variant, we align the signs of the standardized responses and average them with equal weights.}
\label{fig:pipeline}
\alttext{The upper panel shows the validation scores used to choose a model layer and the ranked coordinate scores used to select a subset. The lower panel follows a held-out variant through the frozen model to a score derived from the selected responses.}
\end{figure*}

Our method ranks variants using the hidden states of a frozen PLM (\cref{fig:pipeline}). The assay-calibrated readout uses reference measurements to select hidden coordinates and determine the sign of each contribution. We evaluate rankings on held-out variants across five models and use matched controls to assess the contributions of coordinate selection and sign alignment. We also examine how gains vary with the strength of the likelihood baseline and the number of reference labels.

\section{Background}
\label{sec:background}

\subsection{Variant-effect prediction with protein language models}
Protein language models are trained on large sequence databases with masked or autoregressive objectives. A common score for a substitution compares the model's probability for the substituted residue with its probability for the wild-type residue at the same position~\citep{rives2021esm1b,meier2021esm1v,lin2023esm2}. We evaluated variant rankings on ProteinGym, Tasks Assessing Protein Embeddings (TAPE), the protein G B1 domain (GB1) splits of Fitness Landscape Inference for Proteins (FLIP), and FLIP2~\citep{notin2023proteingym,tsuboyama2023megascale,rao2019tape,dallago2021flip,didi2026flip2}.

Protein sequence patterns reflect multiple evolutionary constraints, including those related to stability, activity and interactions. An assay typically measures one property under specific experimental conditions. The extent to which model likelihood tracks that property can therefore vary from one assay to another.

Generative models of evolutionary data score variants against a family-specific distribution rather than a single sequence likelihood~\citep{laine2019gemme,frazer2021eve}, and related predictors extend family-specific scoring to proteome-wide missense interpretation~\citep{cheng2023alphamissense,brandes2023esm1b}. Retrieval and alignment-based methods condition the score on homologues at inference time~\citep{notin2022tranception,notin2022trancepteve,rao2021msa}. Structure-aware models add a structural prior, either through a quantized structure vocabulary, through inverse folding or through multi-scale representations~\citep{li2024prosst,su2024saprot,hsu2022esmif1,zhang2024s3f}. Other work examines how model scale affects fitness prediction~\citep{fournier2024amplify}.

Other approaches learn sequence--fitness relationships from experimental labels, either by fitting predictors on PLM embeddings~\citep{marquet2024vespag} or by modelling the label distribution directly~\citep{notin2023proteinnpt,groth2024kermut}. VESM combines complementary predictions from the ESM family through co-distillation, improving variant-effect prediction within a sequence-only model~\citep{dinh2026vesm}. These approaches leave open how much assay information remains accessible in hidden states when likelihood correlates weakly with measurements.

Related studies address the use of limited experimental labels through weak supervision or benchmark the performance of feature extraction and fine-tuning~\citep{deguchi2025weaksupervision,bikias2025plmfit}. Here, the equal-weight readout tests whether held-out assay ordering is accessible from the native coordinates of a fixed representation. Reference labels guide coordinate selection and orientation.

\subsection{Reading properties from frozen representations}
Probing studies use simple predictors to test which properties can be inferred from a fixed representation~\citep{alain2016probes,hewitt2019structural,belinkov2022probing}. A sparse probe can restrict the prediction to a subset of the original representation dimensions~\citep{gurnee2023haystack}. Because multiple features can share a coordinate~\citep{elhage2022superposition}, sparse autoencoders learn larger feature dictionaries. In proteins, these features can be associated with structure or function and used for prediction with few labels~\citep{simon2025interplm,gujral2025sparse,tsui2025lowN}. Recent work has examined how to interpret such features in protein models~\citep{adams2025mechanistic,hunklinger2026xai}. We retain the model's original coordinates so that each contribution to the score can be traced to a dimension of the frozen representation.

\section{Results}
\label{sec:results}

\subsection{Assay-conditioned recovery from frozen representations}
\label{sec:design}
We selected one representation layer per backbone using training data. For each assay, we used reference measurements to select coordinates and align their signs. When a valid wild-type sequence is available, the representation summarizes changes at the mutated positions relative to the wild type. Otherwise, it averages responses across the sequence. We standardize coordinate responses using training data and average the selected, sign-aligned responses to score held-out variants (\cref{fig:pipeline}).

We evaluated 67 settings, each pairing a backbone with an assay or benchmark split. Of the 35 ESM2 and 32 ProSST settings, 13 and 16, respectively, met the backbone-specific criteria for weak absolute correlation between likelihood and measured effects. We defined these groups retrospectively using test-set correlations. The 13 ESM2 settings comprise eight ProteinGym assays, two TAPE tasks and three FLIP2 splits. Supplementary Table~\ref{tab:supppanels} lists the panels for each analysis.

The comparison with zero-shot likelihood measures the gain obtained with access to reference labels. To isolate the contributions of coordinate selection and sign alignment, we compared readouts using the same reference variants.

\subsection{Improved variant ranking when likelihood correlates weakly with measured effects}
\label{sec:recovery}
\begin{figure*}[!tp]
\centering
\includegraphics[width=6.86in]{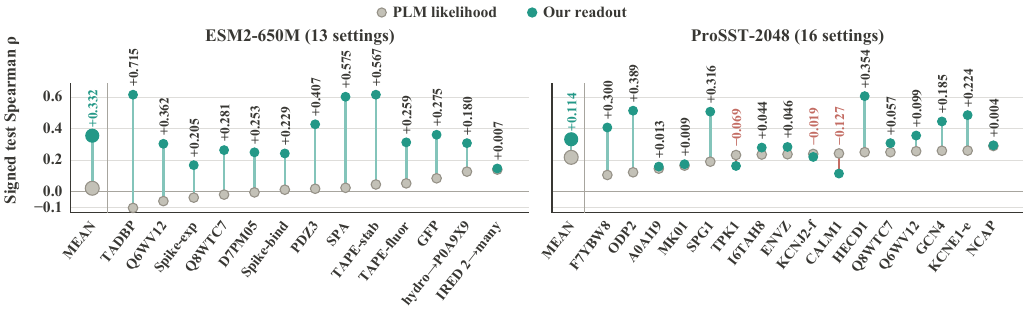}
\caption{\textbf{Variant ranking in settings with weak likelihood--assay correlations.} Each pair compares signed test Spearman correlations for zero-shot likelihood and our readout with all reference labels. The absolute correlation between likelihood and measured effects is at most 0.15 for ESM2 and 0.30 for ProSST. Numbers above the pairs give the change in correlation (readout minus likelihood). The first pair in each panel shows the unweighted mean across settings. Supplementary Table~\ref{tab:supppct} reports individual results and partial-label analyses.}
\label{fig:recovery}
\alttext{Two panels of connected point pairs, one for each backbone. Each pair shows the correlations for likelihood and the readout in one setting. The readout point is higher in all thirteen ESM2 settings and in thirteen of sixteen ProSST settings.}
\end{figure*}

With all reference labels, our method improved signed test Spearman correlation in all 13 ESM2 settings and 13 of 16 ProSST settings (\cref{fig:recovery}). For ESM2, the mean correlation increased from 0.023 to 0.355, with a mean paired gain of 0.332 (95\% CI 0.235--0.434). For ProSST, it increased from 0.218 to 0.333, with a mean paired gain of 0.114 (95\% CI 0.041--0.191). The Holm-adjusted $P$ values for the paired Wilcoxon signed-rank tests were 0.00049 and 0.016, respectively.

We also examined how mean gains varied with the likelihood cutoff in a separate analysis of 46 ProteinGym settings (Supplementary Table~\ref{tab:suppthresholds}). This analysis used signed baseline correlations. At the strictest cutoff ($\spr<0.10$), the eight eligible settings had a mean gain of 0.362. Mean gains remained positive across all five nested cutoffs, reaching 0.197 at $\spr<0.30$. The groups overlap, so the trend is descriptive.

\subsection{A shared panel shows gains across four sequence models}
\label{sec:backbones}
We evaluated ESM2, ESMC, CARP and VESM on a shared panel of eight ProteinGym assays~\citep{lin2023esm2,esm2024esmc,yang2024carp,dinh2026vesm}. Across the four models, we obtained mean correlations of 0.263--0.293 using 5\% of the reference labels and 0.347--0.385 using all reference labels. For each model, the mean correlation exceeded that of matched Random-$K$ readouts at all four budgets (\cref{tab:backbones}).

For VESM, the mean correlation was $-0.008$ for likelihood and rose to 0.263 with 5\% of the reference labels and 0.356 with all reference labels.

\begin{table}[t]
\caption{\textbf{Mean signed test Spearman correlations on eight ProteinGym assays shared by four sequence models.} We selected the assays using likelihood correlations for ESM2, ESMC and CARP before evaluating VESM. This set differs from the eight ESM2 assays used for the ablations. Random-$K$ uses the same number of coordinates and the same reference variants as our readout. Percentages refer to the available reference labels for each assay.}
\label{tab:backbones}
\centering\tabstyle
\begin{tabular*}{\columnwidth}{@{\extracolsep{\fill}}lrrrr@{}}
\bibtoprule
Readout & ESM2 & ESMC & CARP & VESM \\
\bibmidrule
Likelihood & .042 & .022 & $-.011$ & $-.008$ \\
\bibmidrule
\multicolumn{5}{l}{5\% reference labels} \\
\rowours Our readout & .267 & .293 & .291 & .263 \\
Random-$K$ & .207 & .211 & .217 & .196 \\
\multicolumn{5}{l}{10\% reference labels} \\
\rowours Our readout & .305 & .331 & .322 & .296 \\
Random-$K$ & .240 & .234 & .246 & .221 \\
\multicolumn{5}{l}{50\% reference labels} \\
\rowours Our readout & .340 & .378 & .358 & .341 \\
Random-$K$ & .263 & .277 & .285 & .259 \\
\multicolumn{5}{l}{100\% reference labels} \\
\rowours Our readout & .347 & .385 & .360 & .356 \\
Random-$K$ & .268 & .297 & .301 & .271 \\
\bibbottomrule
\end{tabular*}

\end{table}

\begin{figure*}[!tp]
\centering
\includegraphics[width=7in]{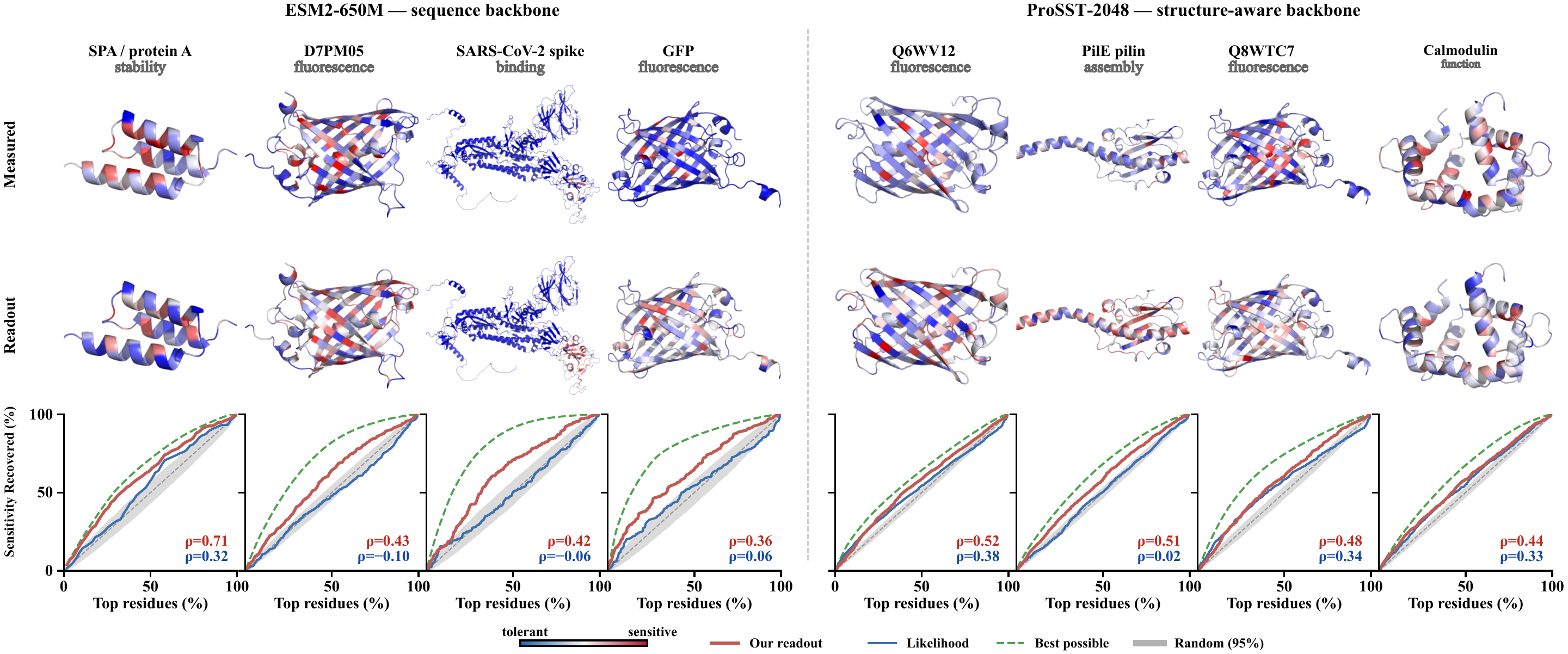}
\caption{\textbf{Measured and predicted residue sensitivity in eight illustrative examples.} The left four examples use ESM2 and the right four use ProSST. The top and middle rows show measured and predicted sensitivities, respectively, from tolerant (blue) to sensitive (red). The bottom row shows cumulative measured sensitivity as a percentage of the total for each protein as residues are added in rank order. Insets give residue-level Spearman correlations for the readout (red) and likelihood (blue). The dashed curve shows the best attainable ordering and the grey band shows the 95\% range for random orderings.}
\label{fig:residues}
\alttext{Three stacked rows of panels, four ESM2 assays on the left of a dividing line and four ProSST assays on the right. The top row shows ribbon structures coloured by measured residue sensitivity and the middle row shows the same structures coloured by the predicted sensitivity, with blue for tolerant and red for sensitive positions. The bottom row plots the percentage of total measured sensitivity recovered against the percentage of top-ranked residues, comparing the readout in red, likelihood in blue, the best attainable ordering as a green dashed curve and a grey band for random ordering. Inset values give the residue-level correlation for both scores.}
\end{figure*}

\subsection{Coordinate selection and sign alignment both improve variant ranking}
\label{sec:components}
The ablation analysis used eight ESM2 assays and 16 ProSST assays from ProteinGym (Supplementary Table~\ref{tab:suppablation}). With all reference labels, randomly selected coordinates with individually aligned signs yielded mean correlations of 0.274 and 0.237, respectively. Selecting coordinates by agreement with the assay increased these values to 0.351 and 0.333. Selection by response variance yielded 0.274 and 0.226.

In the global-sign control, a single sign replaces the individual coordinate signs. Full-budget correlations fall to 0.136 for ESM2 and 0.097 for ProSST. Orienting each coordinate allows responses that increase and decrease with the measured property to contribute in the same direction. Both PCA readouts yield lower correlations than the oriented, assay-selected readout, and correlations approach zero when the reference labels are permuted.

Mean correlations were less sensitive to subset size. Across both models and all reported budgets, fixed $K=32$ differed from the adaptive readout by at most 0.007 in mean correlation. On ESM2, fixed $K=64$ gave correlations 0.001--0.002 higher than the adaptive readout.

\subsection{Residue-level agreement and enrichment at annotated functional sites}
\label{sec:correspondence}
We compared score distributions for held-out variants with high and low measured effects in eight ESM2 and eight ProSST settings (Supplementary Fig.~\ref{fig:suppoutcomes}). In assays where likelihood scores overlapped substantially between the two groups, the readout separated the two groups more clearly. We used the outcome groups only for visualization.

Across the eight assays in the ESM2 residue analysis, mean residue-level Spearman correlation increased from 0.026 for likelihood to 0.473 for the readout. \Cref{fig:residues} illustrates four ESM2 and four ProSST examples. For ESM2, the correlations for the readout and likelihood were 0.71 and 0.32 for SPA stability and 0.42 and $-0.06$ for spike binding, respectively. For ProSST, the corresponding correlations for PilE assembly were 0.51 and 0.02. Dense residue--amino-acid maps for eight proteins with near-complete single-mutant coverage retain both axes and reach per-map signed correlations of 0.62--0.77 (Supplementary Fig.~\ref{fig:suppdms}).

In a separate comparison across eight assays, annotated functional sites were enriched among the most sensitive residues in the six assays with the highest variant-level correlations (Supplementary Fig.~\ref{fig:sites}).

\subsection{Recovery across reference-label budgets and likelihood regimes}
\label{sec:budgets}
\begin{figure}[!tp]
\centering
\includegraphics[width=\linewidth]{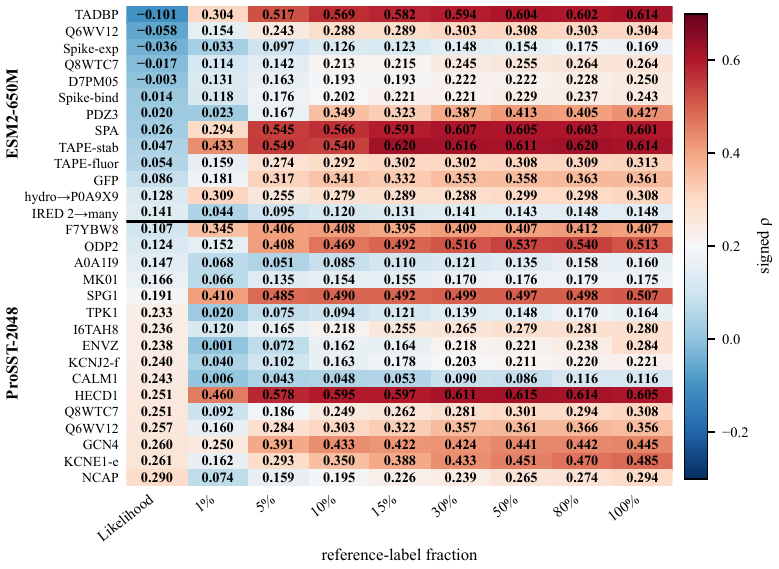}
\caption{\textbf{Recovery across reference-label budgets.} Each row shows signed test Spearman correlations for one of 13 ESM2 settings (top) or 16 ProSST settings (bottom). The first column gives the likelihood baseline. The remaining columns show results for the readout using 1\% to 100\% of each training pool. Supplementary Table~\ref{tab:supppct} lists the values.}
\label{fig:budget-heatmap}
\alttext{Heatmap of 29 settings with lower correlations in blue and higher correlations in red. The rows for SPA and TAPE stability turn deep red at 5\% of the reference labels. The colour changes more gradually for KCNE1 expression and ENVZ.}
\end{figure}

With the layer fixed for each backbone, using 5\% of the reference labels for coordinate selection and sign alignment yielded mean correlations of 0.272 for ESM2 and 0.240 for ProSST on the primary panels, compared with 0.355 and 0.333 using all reference labels (\cref{fig:budget-heatmap}).

Across the two TAPE tasks, mean correlation rose from 0.050 for likelihood to 0.412 with 5\% of the reference labels and 0.464 with all labels. Across the three GB1 splits, the corresponding values were 0.256, 0.340 and 0.468 (Supplementary Table~\ref{tab:suppbudgets}).

SPA and TAPE stability reach approximately 0.55 at 5\% labels, close to full-budget values of 0.60 and 0.61. ProSST recovery for KCNE1 expression rises from 0.29 to 0.48 between 5\% and 100\%, and ENVZ rises from 0.07 to 0.28. The number of labels at a given fraction varies with the size of each assay's training pool.

Across all 16 FLIP2 splits evaluated with ESM2, the mean correlation for zero-shot likelihood (0.332) exceeded that for our readout at every label budget, even with the full reference pool (0.259). Supplementary Fig.~\ref{fig:scope-sweep} shows the gain relative to likelihood across all 67 settings.

\section{Discussion}
\label{sec:discussion}
A weak correlation between likelihood and measured variant effects can obscure information available in a model's hidden states. With reference measurements from the same assay, our method improved the ranking of held-out variants in all 13 ESM2 settings and 13 of 16 ProSST settings selected for weak likelihood--assay correlations. The comparison with zero-shot likelihood quantifies the gain from using reference labels together with the frozen representation.

The matched controls help explain the gains. Even randomly selected coordinates supported useful rankings when their signs were aligned with the assay measurements. Selecting coordinates by agreement with those measurements improved the rankings further. The drop in performance with a single global sign is consistent with cancellation between coordinates that respond in opposite directions. Mean performance varied relatively little with subset size. Under the assumptions in the supplementary material, shifting and rescaling individual coordinates leaves the readout unchanged. Rotations can change which coordinates are selected, so we interpret the selected set as a predictive combination.

The gains extended to the structure-aware ProSST model and to VESM, a sequence model distilled for variant-effect prediction. The shared panel provides a particularly informative comparison for VESM because its scores played no role in assay selection. Its mean likelihood correlation was close to zero on that panel, yet a readout of the same frozen model recovered part of the experimental ordering.

At the residue level, the six assays with the highest variant-level correlations also showed enrichment of annotated sites. In the remaining two assays, only the measured sensitivity maps showed enrichment (Supplementary Fig.~\ref{fig:sites}).

The benefits varied across assays and benchmarks. In some assays, using 5\% of the reference labels at a fixed layer approached the performance obtained with the full reference set. In others, performance continued to improve as the reference set grew. The baseline correlation enters both the retrospective grouping and the calculation of the gain, so the relationship between baseline strength and gain is descriptive. Whether early measurements can predict the benefit of collecting more labels remains an open question.

For assays in which likelihood ranks variants poorly, a calibrated readout of frozen representations can recover information about the measured property without updating the protein language model.

\section{Materials and methods}
\label{sec:methods}

\subsection{Datasets, analysis panels and label use}
The ESM2 evaluation includes 16 FLIP2 splits~\citep{didi2026flip2}, two TAPE tasks~\citep{rao2019tape}, three GB1 splits~\citep{dallago2021flip} and a locked 14-assay ProteinGym panel containing eight assays with weak likelihood--assay correlations and six comparison assays~\citep{notin2023proteingym}. ProteinGym aggregates deep mutational scanning assays that differ in protein, measured property and mutation depth, including large-scale folding-stability measurements~\citep{tsuboyama2023megascale}. For ProSST, structure, length and sample-size eligibility criteria yield 32 eligible assays.

Among eligible settings, we defined weak likelihood--assay agreement as an absolute test-set Spearman correlation of at most 0.15 for ESM2 and 0.30 for ProSST. We applied these thresholds separately within each backbone, without using the gain from the readout to select settings. The shared panel for four sequence models was selected using ESM2, ESMC and CARP scores before VESM evaluation. Supplementary Table~\ref{tab:supppanels} lists the panels for the individual analyses.

For the main variant-ranking analysis, each setting has a reference partition and a disjoint test partition. The reference partition supplies labels for readout construction. We use test labels for evaluation and retrospective grouping. Each label budget specifies the fraction of the training label pool used for coordinate selection and sign alignment at a previously selected layer. Layer calibration is held fixed across budgets. Partial-budget comparisons average ten draws with identical sampled indices across methods, using seed $1000+d$ for draw $d$. At the full label budget, we used the entire reference pool once.

\subsection{Protein language model backbones}
We evaluated five frozen backbones. ESM2-650M is a sequence-only masked language model~\citep{lin2023esm2}, and ESM Cambrian (ESMC) is a later sequence model from the same family~\citep{esm2024esmc}. CARP replaces the transformer stack with a convolutional architecture~\citep{yang2024carp}. ProSST-2048 conditions a sequence model on a quantized structure vocabulary and so carries an explicit structural prior~\citep{li2024prosst}. VESM is distilled from ESM-family predictions with variant-effect prediction as its training objective~\citep{dinh2026vesm}.

We extracted and cached the hidden representations once per backbone. All matched readouts and controls use the same stored activations.

\subsection{Frozen representations and layer calibration}
Let $\mathbf h_p^\ell(x)\in\mathbb R^D$ denote the hidden response at position $p$ and layer $\ell$ for sequence $x$. We assessed each layer using held-out training variants. In each split, we used the fit partition to construct the readout and scored its predictions on a disjoint validation partition. For ESM2 and ProSST, we averaged the signed validation Spearman scores $\spr$ over $B=100$ splits for each assay,
\begin{equation}
g(\ell)=\frac{1}{B}\sum_{b=1}^{B}\spr\bigl(\hat{\mathbf y}^{\mathrm{val}}_{\ell,b},\mathbf y_b^{\mathrm{val}}\bigr).
\label{eq:layer}
\end{equation}
We averaged these profiles across assays. The main analysis used one fixed nonterminal layer per backbone at every reference-label budget (ESM2 L32, ProSST L11, ESMC L34, CARP L52 and VESM L30). The sensitivity analysis also considered terminal layers (Supplementary Table~\ref{tab:layer-sensitivity}).

For a variant $x$ with a valid source wild type $x^{\mathrm{wt}}$ and mutated positions $\mathcal P(x)$, define
\begin{equation}
\mathbf r(x)=\frac{1}{|\mathcal P(x)|}\sum_{p\in\mathcal P(x)}\bigl[\mathbf h_p^{\ell^*}(x)-\mathbf h_p^{\ell^*}(x^{\mathrm{wt}})\bigr].
\label{eq:response}
\end{equation}
Multi-mutant responses average the changes at their mutated positions. Where a valid source wild type is unavailable, $\mathbf r(x)=T_x^{-1}\sum_{p=1}^{T_x}\mathbf h_p^{\ell^*}(x)$ instead averages residue tokens, excluding special and padding tokens. Each coordinate remains in the native representation basis.

\subsection{Assay-conditioned selection and equal-weight scoring}
For reference variants $\{(x_i,y_i)\}_{i=1}^n$, write $r_{ic}=r_c(x_i)$. The coordinate score measures agreement with the assay ordering. The exact Kendall statistic counts all pairs in the denominator and assigns zero to tied pairs~\citep{kendall1938}.
\begin{equation}
\tau_c=\frac{2}{n(n-1)}\sum_{i<j}\operatorname{sign}(r_{ic}-r_{jc})\operatorname{sign}(y_i-y_j).
\label{eq:kendall}
\end{equation}
The implementation uses $q_c=\tau_c$ for $n\leq600$ and a Spearman rank score as a proxy for larger reference sets. We discard coordinates with training standard deviation at most $10^{-8}$, rank the rest by $s_c=|q_c|$ and set $\sigma_c=+1$ for $q_c\geq0$ and $-1$ otherwise. A geometric elbow in the top $m=\min(D,256)$ ranked scores determines the subset $\mathcal S$ of size $K$~\citep{satopaa2011kneedle}. Writing $s_{(1)}\geq\cdots\geq s_{(m)}$ for those sorted magnitudes, both axes are normalized as $u_j=(j-1)/(m-1)$ and $v_j=(s_{(j)}-s_{(m)})/(s_{(1)}-s_{(m)}+10^{-12})$. With $\tilde v_j=v_1+(v_m-v_1)u_j$ the chord joining the first and last normalized points, the retained subset size is
\begin{equation}
K=\arg\max_{1\leq j\leq m}\bigl(\tilde v_j-v_j\bigr).
\label{eq:elbow}
\end{equation}
The elbow is the point with the largest vertical gap below the chord.

Using the mean $\mu_c$ and standard deviation $\varsigma_c$ from available training-partition sequences, define
\begin{equation}
z_c(x)=\frac{r_c(x)-\mu_c}{\varsigma_c+10^{-9}},\qquad
\hat y(x)=\frac{1}{K}\sum_{c\in\mathcal S}\sigma_c z_c(x).
\label{eq:score}
\end{equation}
Normalization uses training responses without additional labels. The score gives a ranking on a relative scale. Reference labels determine which coordinates enter the score and the sign of each contribution. Each standardized coordinate has the same absolute weight, so the readout requires no regression fit. Ridge and lasso regression, by comparison, estimate coefficient magnitudes under a penalty~\citep{hoerl1970ridge,tibshirani1996lasso}.

\subsection{Readout controls and external references}
Masked-marginal likelihood is the assay-agnostic reference. We compared readouts using the same frozen representations, selected layer and reference variants. Random-$K$ draws $K$ eligible coordinates uniformly without replacement, matching the size chosen by the elbow. TopVar-$K$ ranks coordinates by training response variance and uses reference labels to align their signs. PCA-PC1 and PCA-top5 score variants from the leading principal component or the leading five components of the training responses~\citep{jolliffe2002pca}. The global-sign control retains the selected coordinates and applies a single sign chosen on the reference partition. The permutation control shuffles reference labels before coordinate selection. Fixed-size variants replace the elbow with a preset $K$.

Published ESM-1b, ESMC, ProGen3, ProSST and TranceptEVE scores are compared on matched ProteinGym assay identifiers using their official protocols~\citep{rives2021esm1b,esm2024esmc,bhatnagar2025progen3,li2024prosst,notin2022trancepteve}. We report the published scores for context. The predictors differ in their use of supervision and training resources.

\subsection{Functional-site localization}
Annotations are UniProt records of type \texttt{ACT\_SITE}, \texttt{BINDING} or \texttt{METAL}. Single substitutions are scored with two-fold cross-fitting, so every variant receives a prediction from a readout built on the other half and every residue has an out-of-fold score. Per-residue sensitivity is the mean over substitutions at that position of the sign-flipped standardized score, computed separately for measured effects and predictions from the readout. Annotated positions are aligned to each assay wild type by residue identity, which matches at every evaluated position for six assays and at 97 and 98\% for the other two. Enrichment is the Mann--Whitney probability that an annotated residue ranks more sensitive than an unannotated one. We report results for all eight eligible assays.

\subsection{Evaluation and statistical analysis}
We evaluated predictions using signed Spearman rank scores~\citep{spearman1904}. The supplementary methods describe rank assignment and normalization in the experimental and released evaluation code. Each setting contributes equally to the panel mean. Multiple settings can involve the same protein. We calculated residue-level correlations separately using residue sensitivities.

We used two-sided Wilcoxon signed-rank tests to assess paired differences in signed Spearman correlation across settings~\citep{wilcoxon1945}. We adjusted the two primary $P$ values jointly using Holm's procedure~\citep{holm1979}. We estimated 95\% confidence intervals for mean gains using 10,000 percentile bootstrap resamples of the paired differences. The separate cutoff analysis pools the 14 ESM2 and 32 ProSST ProteinGym settings. At each cutoff $c$, it includes settings with signed baseline correlation $\spr<c$ (Supplementary Table~\ref{tab:suppthresholds}).

The experiments used Python 3.10.20, PyTorch 2.1.2 with CUDA 12.1, scikit-learn 1.7.2, NumPy 1.26.4 and SciPy 1.15.3 on an NVIDIA RTX A6000.

\subsection{Use of AI-assisted technologies}
Generative AI tools assisted with language editing, manuscript organization, figure labels and consistency checks on reported summaries. The supplementary material describes these uses. The authors designed the study, carried out the analyses and take responsibility for the content.

\begin{samepage}
\section{Key points}
\begin{itemize}
\item Frozen protein language models can retain information about measured variant effects even when likelihood scores rank variants poorly.
\item With all reference labels, our method improved variant rankings in 13 of 13 ESM2 settings and 13 of 16 ProSST settings selected for weak likelihood--assay correlations.
\item Selecting coordinates by agreement with assay measurements and aligning their signs both improved rankings in matched comparisons.
\item Gains varied with label availability and benchmark, with zero-shot likelihood retaining a higher mean correlation on FLIP2 at every budget tested.
\item Predicted residue sensitivities showed enrichment of annotated functional sites in the six assays with the highest variant-level correlations among eight examined.
\end{itemize}
\end{samepage}

\section{Supplementary data}
Supplementary Tables~\ref{tab:supppanels}--\ref{tab:suppsettings} describe the evaluation panels and readout settings. Tables~\ref{tab:suppthresholds}--\ref{tab:pg-recovery} report cutoff analyses, ablations, label budgets, layer sensitivity and comparisons with published predictors. Supplementary Figures~\ref{fig:supplayers}--\ref{fig:scope-sweep} show layer profiles, t-SNE projections, mutational maps, outcome distributions, functional-site enrichment and gains across likelihood regimes. The supplementary methods also derive the conditions for coordinate-wise affine invariance.

\section{Data and code availability}
Measurements are available from ProteinGym~\citep{notin2023proteingym}, TAPE~\citep{rao2019tape}, the GB1 splits of FLIP~\citep{dallago2021flip} and FLIP2~\citep{didi2026flip2}. Functional-site annotations are available from \href{https://www.uniprot.org/}{UniProt}~\citep{uniprot2025}. No new experimental data were generated.

\href{https://github.com/hongyi-lab/SeqNeuronVEP/releases/tag/v0.1.0}{The evaluation code (v0.1.0)}, archived on Zenodo~\citep{gao2026seqneuronvep}, includes routines for calculating correlations, estimating confidence intervals and performing statistical tests.

\section{Author biographies}
\textbf{Hongyi Gao} is a third-year Bachelor of Engineering (Aeronautical Engineering) Honours student at the University of Sydney, researching foundation models, representation learning and interpretable machine learning in the Multimedia Computing Laboratory.

\textbf{Chuancheng Shi} is an MPhil candidate at the University of Sydney. His research covers generative artificial intelligence and large language models, with a current focus on mechanistic interpretability.

\textbf{Wenze Ding} is a postdoctoral research fellow at the University of Sydney. His research focuses on machine learning methods for protein structure prediction, protein design and single-cell omics analysis.

\textbf{Yanli Li} received his PhD from the University of Sydney in 2024, following an MSc from the University of Technology Sydney. He is a postdoctoral researcher working primarily on bioinformatics.

\textbf{Xiaochen Liu} is a researcher at the University of Sydney, specialising in computational physics, molecular dynamics, high-dimensional data analysis and complex systems modelling for biomedical engineering applications.

\textbf{Jingjing You} is an Associate Professor at the University of Sydney and a Sydney Horizon Fellow. Her research focuses on biomaterials, regenerative medicine and translational approaches to tissue engineering.

\textbf{Ken-Tye Yong} is a Professor of Biomedical Engineering at the University of Sydney, specialising in nanobiophotonics, nanotechnology, computational modelling and artificial intelligence for biomedical discovery and translational applications.

\textbf{Kun Hu} is a lecturer at the School of Science, Edith Cowan University, and was previously a postdoctoral research associate at the University of Sydney. His research focuses on multimedia computing, artificial intelligence and AI for science.

\textbf{Zhiyong Wang} is a Professor and Director of the Multimedia Computing Laboratory, School of Computer Science, the University of Sydney. His research interests include multimedia computing and its applications in health, medicine and agriculture.

\section{Conflict of interest}
None declared.

\section{Author contributions}
H.G.: conceptualization, methodology, software, formal analysis, investigation, data curation, visualization, writing -- original draft. C.S.: visualization, writing -- review and editing. W.D., Y.L. and X.L.: writing -- review and editing. J.Y.: guidance on manuscript writing. K.-T.Y. and K.H.: writing -- review and editing. Z.W.: conceptualization, supervision, resources, writing -- review and editing.

\bibliographystyle{bib-scimed}
\setlength{\bibsep}{3.2pt plus .4pt minus 1pt}
\AddToHookNext{env/thebibliography/begin}{\interlinepenalty=10000\relax}
\AddToHook{cmd/bibitem/before}[bib-balance]{\bibBalanceLastPage}
\bibliography{ref}
\label{bib:last-page}

\onecolumn
\raggedbottom
\pagestyle{bibworking}
\renewcommand{\bibshorttitle}{Supplementary material}
\makeatletter
\setlength{\@fpsep}{14pt}
\makeatother
\setcounter{figure}{0}
\setcounter{table}{0}
\setcounter{equation}{0}
\renewcommand{\thefigure}{S\arabic{figure}}
\renewcommand{\thetable}{S\arabic{table}}
\renewcommand{\theequation}{S\arabic{equation}}
\renewcommand{\theHfigure}{supp.\arabic{figure}}
\renewcommand{\theHtable}{supp.\arabic{table}}
\renewcommand{\theHequation}{supp.\arabic{equation}}
\pdfbookmark[0]{Supplementary material}{supplementary}
\noindent{\fontsize{17bp}{20bp}\selectfont\bfseries Supplementary material\par}
\vspace{4pt}
\fontsize{9.5bp}{12bp}\selectfont
\noindent Supporting methods, panel definitions, sensitivity analyses and additional visualizations.\par

\section{Method Details}
\label{sec:suppmethod}

\subsection{Evaluation panels and data splits}
\Cref{tab:supppanels} lists the settings in each analysis. At a fixed layer, each reference fraction determines how many labels we use to select coordinates and align their signs. With few labels, the selected coordinates can vary across draws. We used the same reference variants for all methods in each draw, with seed $1000+d$ for draw $d$. At 100\% we used the entire training pool once.

\begin{table}[!htbp]
\caption{\textbf{Evaluation panels.}
Panels used in the main and supplementary analyses. Counts refer to backbone--assay settings unless a shared assay panel is specified.}
\label{tab:supppanels}
\centering
\tabstyle
\begin{tabularx}{\linewidth}{llcX}
\bibtoprule
Analysis & Backbone & Number of settings & Role \\
\bibmidrule
All settings & ESM2 / ProSST & 35 / 32 & ESM2 includes 14 ProteinGym assays, two TAPE tasks, three GB1 splits and 16 FLIP2 splits. ProSST includes 32 ProteinGym assays. \\
Main comparison & ESM2 / ProSST & 13 / 16 & $|\spr|\leq0.15$ for ESM2 and $|\spr|\leq0.30$ for ProSST. ESM2 includes eight ProteinGym assays, two TAPE tasks and three FLIP2 splits. \\
Signed cutoff analysis & ESM2 / ProSST & 14 / 32 eligible & ProteinGym only. At each cutoff, 8--24 settings contribute to the pooled mean (Table~\ref{tab:suppthresholds}). \\
Readout ablations & ESM2 / ProSST & 8 / 16 & ProteinGym settings from the main comparison (Table~\ref{tab:suppablation}). \\
Outcome distributions & ESM2 / ProSST & 8 / 8 & Separation of measured high and low outcomes. \\
Cross-model comparison & ESM2, ESMC, CARP, VESM & 8 shared assays & Separate ProteinGym panel selected before evaluating VESM (main Table~\ref{tab:backbones}). \\
Residue sensitivity & ESM2 / ProSST & 4 / 4 displayed & Four of the eight ESM2 assays in the residue-level mean and four ProSST examples (main Figure~\ref{fig:residues}). \\
Functional sites & ESM2 & 8 assays & Comparison with UniProt annotations using two-fold cross-fitting (Figure~\ref{fig:sites}). \\
t-SNE gallery & ESM2 / ProSST & 8 / 8 & Selected-coordinate visualization \\
Dense DMS maps & ESM2 / ProSST & 4 / 4 & Residue--amino-acid recovery \\
\bibbottomrule
\end{tabularx}

\end{table}

\subsection{Shared readout and evaluation settings}
The PLMs remain frozen and their hidden representations are cached before
readout construction. \Cref{tab:suppsettings} gives the settings shared
across the matched comparisons.

\begin{table}[!htbp]
\caption{\textbf{Readout and evaluation settings.}
Test labels are reserved for evaluation and retrospective grouping. The readout uses training data for layer calibration, coordinate selection, sign alignment and standardization.}
\label{tab:suppsettings}
\centering
\tabstyle
\begin{tabularx}{\linewidth}{lXlX}
\bibtoprule
Component & Setting & Component & Setting \\
\bibmidrule
Layer splits (ESM2, ProSST) & $B=100$ & Maximum elbow search & $K_{\max}=256$ \\
Reference fractions & Analysis-specific & Partial-budget draws & 10 matched draws \\
Draw seeds & $1000+d$ & Constant-coordinate cutoff & $\varsigma_c\leq10^{-8}$ \\
Standardization offset & $10^{-9}$ & Multiplicity control & Holm step-down \\
Bootstrap replicates & 10,000 & Confidence level & 95\% \\
Layer validation & Signed Spearman $\spr$ & Test metric & Signed Spearman $\spr$ \\
Coordinate score ($n\leq600$) & Kendall $\tau$ & Coordinate score ($n>600$) & Spearman proxy \\
Panel aggregation & Mean across settings & Paired test & Two-sided Wilcoxon \\
ESM2 layer & L32 & ProSST layer & L11 \\
\bibbottomrule
\end{tabularx}

\end{table}

\subsection{Coordinate-wise affine invariance}
Consider the idealized readout with exact Kendall scores, zero standardization offset, unchanged eligible coordinates and nonzero coordinate rank correlations. For $r'_c(x)=a_c r_c(x)+b_c$ with $a_c\neq0$, recomputing selection,
orientation, and reference standardization on the same reference set leaves
the selected subset and final score unchanged. Indeed,
\[
\begin{aligned}
\tau'_c&=\operatorname{sign}(a_c)\tau_c,\\
\sigma'_c&=\operatorname{sign}(a_c)\sigma_c,\\
z'_c(x)&=\operatorname{sign}(a_c)z_c(x).
\end{aligned}
\]
Thus, $|\tau'_c|=|\tau_c|$ and $\sigma'_c z'_c(x)=\sigma_c z_c(x)$. The result holds for coordinate-wise transformations under the assumptions above. In the implementation, rescaling can affect standardization through the $10^{-9}$ offset and coordinate eligibility through the $10^{-8}$ cutoff.

\subsection{Execution environment}
Experiments use Python 3.10.20, PyTorch 2.1.2 with CUDA 12.1,
scikit-learn 1.7.2, NumPy 1.26.4, and SciPy 1.15.3 on an NVIDIA RTX A6000.
The ESM2 L32 and ProSST L11 frozen feature caches are reused across all
matched comparisons.

\subsection{Statistical procedures}
The ProSST layer scan and full-reference evaluation used ordinal ranks, assigning distinct ranks to tied observations. For $N$ observations, we standardized each rank vector using its sample standard deviation and averaged the products of the standardized ranks. For nonconstant inputs, this equals $(N-1)/N$ times the Pearson correlation of the ordinal ranks. The large-sample coordinate score also uses ordinal ranks. The v0.1.0 evaluation routine computes the Pearson correlation of ranks averaged over ties. We weighted settings equally in panel means and computed residue-level correlations separately.

For each setting, the gain is the signed test correlation for our readout minus that for likelihood. The two primary comparisons use two-sided Wilcoxon signed-rank tests on these paired differences~\citep{wilcoxon1945}. Holm's procedure adjusts the two backbone-level $P$ values jointly~\citep{holm1979}. We use 10,000 bootstrap resamples of setting-level differences to obtain percentile intervals for mean gains.

\section{Additional Results}
\label{sec:suppresults}

\subsection{Signed likelihood cutoffs on ProteinGym}
The primary comparison applies backbone-specific thresholds to absolute correlations across the 67 settings. For \cref{tab:suppthresholds}, we pool the 46 ProteinGym settings (14 ESM2 and 32 ProSST) and apply a common cutoff to the signed likelihood correlation. For example, TADBP ($\spr=-0.101$) satisfies $\spr<0.10$. All eight settings below this cutoff are ESM2 assays (\cref{tab:pg-recovery}).

\begin{table}[!htbp]
\caption{\textbf{Mean gain below each signed likelihood cutoff on ProteinGym.} Each row includes all eligible settings with $\spr<c$ at the full reference budget. The groups are nested. Counts are given by model and in total.}
\label{tab:suppthresholds}
\centering
\tabstyle
\begin{tabular*}{\linewidth}{@{\extracolsep{\fill}}lrrrrr@{}}
\bibtoprule
Cutoff $c$ & ESM2 & ProSST & Total $n$ & Mean gain & 95\% CI \\
\bibmidrule
0.10 & 8 & 0 & 8 & +0.362 & [0.256, 0.490] \\
0.15 & 8 & 3 & 11 & +0.327 & [0.226, 0.437] \\
0.20 & 8 & 5 & 13 & +0.302 & [0.204, 0.406] \\
0.25 & 8 & 10 & 18 & +0.211 & [0.114, 0.312] \\
0.30 & 8 & 16 & 24 & +0.197 & [0.119, 0.277] \\
\bibbottomrule
\end{tabular*}
\end{table}

\subsection{Layer selection across backbones}
\begin{figure}[!htbp]
\centering
\includegraphics[width=7in]{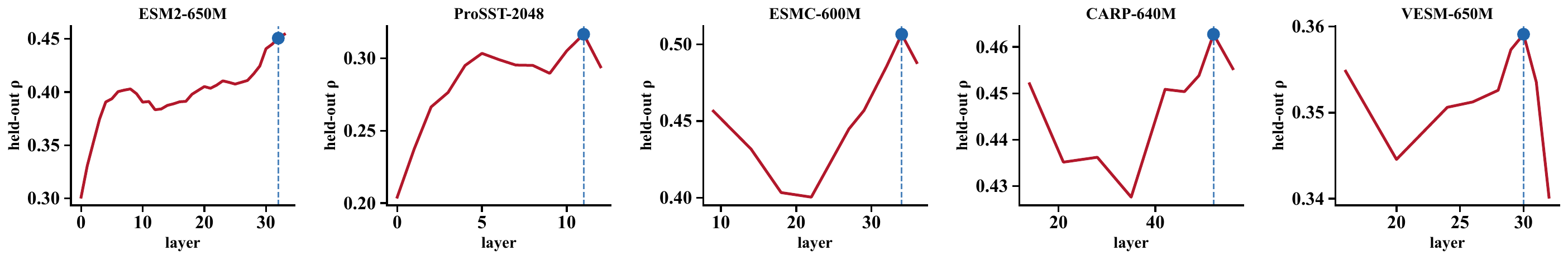}
\caption{\textbf{Held-out performance across representation layers.}
Each curve shows signed Spearman correlation $\spr$ on held-out reference variants.
Blue markers and dashed lines indicate the layers used for prediction
(ESM2 L32, ProSST L11, ESMC L34, CARP L52 and VESM L30).
Layer selection uses only training data.}
\label{fig:supplayers}

\end{figure}

\Cref{fig:supplayers} shows held-out performance across layers for all five backbones. For ESM2 and ProSST, we averaged validation scores across assays within each of 100 splits and recorded which layer ranked first, including the terminal layer in this comparison (\cref{tab:layer-sensitivity}). For ProSST, we sampled up to 2,000 training variants per assay and split them 70:30 between fitting and validation. Layer calibration preceded the label-budget comparisons.

\subsection{Readout and subset-size controls}
\Cref{tab:suppablation} compares readouts on matched reference samples. Coordinate selection and sign alignment both increased mean correlations. Correlations were close to zero with permuted labels. On ESM2, fixed $K=64$ yielded higher mean correlations than the elbow rule at each budget, with a difference of 0.002 at the full budget.

\begin{table}[!htbp]
\caption{\textbf{Readout and subset-size ablations.}
Mean signed Spearman correlations across matched reference draws, for eight
ESM2 assays and 16 ProSST assays. The upper block compares coordinate selection,
sign alignment, alternative projections and label permutation against the
elbow-selected readout. The lower block reports fixed subset sizes of
8, 16, 32 and 64 for ESM2 and 32 for ProSST.}
\label{tab:suppablation}
\centering
\tabstyle
\begin{tabularx}{\linewidth}{l*{8}{Y}}
\bibtoprule
& \multicolumn{4}{c}{ESM2-650M} & \multicolumn{4}{c}{ProSST-2048} \\
\cmidrule(lr){2-5}\cmidrule(lr){6-9}
Readout & 5\% & 10\% & 50\% & 100\% & 5\% & 10\% & 50\% & 100\% \\
\bibmidrule
Likelihood & $-0.011$ & $-0.011$ & $-0.011$ & $-0.011$ & 0.218 & 0.218 & 0.218 & 0.218 \\
Random-$K$ & 0.207 & 0.235 & 0.265 & 0.274 & 0.166 & 0.190 & 0.227 & 0.237 \\
TopVar-$K$ & 0.218 & 0.240 & 0.266 & 0.274 & 0.169 & 0.188 & 0.227 & 0.226 \\
PCA-PC1 & 0.069 & 0.072 & 0.098 & 0.103 & 0.072 & 0.076 & 0.078 & 0.079 \\
PCA-top5 & 0.075 & 0.071 & 0.079 & 0.060 & 0.068 & 0.071 & 0.067 & 0.043 \\
Global sign & 0.101 & 0.112 & 0.130 & 0.136 & 0.059 & 0.071 & 0.079 & 0.097 \\
Label permutation & 0.000 & $-0.018$ & $-0.010$ & $-0.027$ & $-0.009$ & 0.010 & $-0.002$ & 0.047 \\
\bibmidrule
\rowours Our readout (elbow-$K$) & 0.275 & 0.312 & 0.342 & 0.351 & 0.240 & 0.276 & 0.321 & 0.333 \\
\bibmidrule
\multicolumn{9}{l}{\textit{Fixed subset size}} \\
Fixed-$K$ (8) & 0.257 & 0.294 & 0.327 & 0.327 & --- & --- & --- & --- \\
Fixed-$K$ (16) & 0.266 & 0.302 & 0.337 & 0.337 & --- & --- & --- & --- \\
Fixed-$K$ (32) & 0.271 & 0.308 & 0.341 & 0.344 & 0.235 & 0.273 & 0.315 & 0.332 \\
Fixed-$K$ (64) & \textbf{0.277} & \textbf{0.313} & \textbf{0.343} & \textbf{0.353} & --- & --- & --- & --- \\
\bibbottomrule
\end{tabularx}

\end{table}

\subsection{Label budgets beyond ProteinGym}
\Cref{tab:suppbudgets} reports results for the two TAPE tasks and all three GB1 splits. Across all 16 FLIP2 splits, the mean correlation was 0.332 for likelihood and 0.259 for the readout with all reference labels. Figure~\ref{fig:budget-heatmap} shows the three FLIP2 splits that met the primary selection criterion.

\begin{table}[!htbp]
\caption{\textbf{Recovery beyond ProteinGym.}
ESM2 mean signed test Spearman correlations across two TAPE tasks and three
GB1 splits. Percentages denote the fraction of available reference labels used
by the readout.}
\label{tab:suppbudgets}
\centering
\tabstyle
\begin{tabular*}{\linewidth}{@{\extracolsep{\fill}}lrrrrr@{}}
\bibtoprule
Panel & Likelihood & 5\% & 10\% & 50\% & 100\% \\
\bibmidrule
TAPE (2) & 0.050 & 0.412 & 0.416 & 0.460 & 0.464 \\
GB1 (3) & 0.256 & 0.340 & 0.353 & 0.453 & 0.468 \\
\bibbottomrule
\end{tabular*}
\end{table}

\subsection{Per-setting recovery across label budgets}
\Cref{tab:supppct} lists the values plotted in Figure~\ref{fig:budget-heatmap} of the main text. Partial
budgets average ten matched draws; the full pool is evaluated once.

\begin{table}[!htbp]
\caption{\textbf{Per-setting recovery across reference-label budgets.}
Signed test Spearman correlations for the 29 settings in the primary analysis. Percentages are fractions of each training pool. In the ESM2 block, TAPE-stab and TAPE-fluor are TAPE tasks, PDZ3, hydro$\rightarrow$P0A9X9 and IRED 2$\rightarrow$many are FLIP2 splits, and the other eight rows are ProteinGym assays.}
\label{tab:supppct}
\centering
\tabstyle
\renewcommand{\arraystretch}{1.25}
\begin{tabular*}{\linewidth}{@{\extracolsep{\fill}}lrrrrrrrrr@{}}
\bibtoprule
Setting & Lik. & 1\% & 5\% & 10\% & 15\% & 30\% & 50\% & 80\% & 100\% \\
\bibmidrule
\multicolumn{10}{l}{\textit{\textbf{ESM2-650M}}} \\
TADBP & $-$0.101 & 0.304 & 0.517 & 0.569 & 0.582 & 0.594 & 0.604 & 0.602 & 0.614 \\
Q6WV12 & $-$0.058 & 0.154 & 0.243 & 0.288 & 0.289 & 0.303 & 0.308 & 0.303 & 0.304 \\
Spike-exp & $-$0.036 & 0.033 & 0.097 & 0.126 & 0.123 & 0.148 & 0.154 & 0.175 & 0.169 \\
Q8WTC7 & $-$0.017 & 0.114 & 0.142 & 0.213 & 0.215 & 0.245 & 0.255 & 0.264 & 0.264 \\
D7PM05 & $-$0.003 & 0.131 & 0.163 & 0.193 & 0.193 & 0.222 & 0.222 & 0.228 & 0.250 \\
Spike-bind & 0.014 & 0.118 & 0.176 & 0.202 & 0.221 & 0.221 & 0.229 & 0.237 & 0.243 \\
PDZ3 & 0.020 & 0.023 & 0.167 & 0.349 & 0.323 & 0.387 & 0.413 & 0.405 & 0.427 \\
SPA & 0.026 & 0.294 & 0.545 & 0.566 & 0.591 & 0.607 & 0.605 & 0.603 & 0.601 \\
TAPE-stab & 0.047 & 0.433 & 0.549 & 0.540 & 0.620 & 0.616 & 0.611 & 0.620 & 0.614 \\
TAPE-fluor & 0.054 & 0.159 & 0.274 & 0.292 & 0.302 & 0.302 & 0.308 & 0.309 & 0.313 \\
GFP & 0.086 & 0.181 & 0.317 & 0.341 & 0.332 & 0.353 & 0.358 & 0.363 & 0.361 \\
hydro$\rightarrow$P0A9X9 & 0.128 & 0.309 & 0.255 & 0.279 & 0.289 & 0.288 & 0.299 & 0.298 & 0.308 \\
IRED 2$\rightarrow$many & 0.141 & 0.044 & 0.095 & 0.120 & 0.131 & 0.141 & 0.143 & 0.148 & 0.148 \\
\bibmidrule
\multicolumn{10}{l}{\textit{\textbf{ProSST-2048}}} \\
F7YBW8 & 0.107 & 0.345 & 0.406 & 0.408 & 0.395 & 0.409 & 0.407 & 0.412 & 0.407 \\
ODP2 & 0.124 & 0.152 & 0.408 & 0.469 & 0.492 & 0.516 & 0.537 & 0.540 & 0.513 \\
A0A1I9 & 0.147 & 0.068 & 0.051 & 0.085 & 0.110 & 0.121 & 0.135 & 0.158 & 0.160 \\
MK01 & 0.166 & 0.066 & 0.135 & 0.154 & 0.155 & 0.170 & 0.176 & 0.179 & 0.175 \\
SPG1 & 0.191 & 0.410 & 0.485 & 0.490 & 0.492 & 0.499 & 0.497 & 0.498 & 0.507 \\
TPK1 & 0.233 & 0.020 & 0.075 & 0.094 & 0.121 & 0.139 & 0.148 & 0.170 & 0.164 \\
I6TAH8 & 0.236 & 0.120 & 0.165 & 0.218 & 0.255 & 0.265 & 0.279 & 0.281 & 0.280 \\
ENVZ & 0.238 & 0.001 & 0.072 & 0.162 & 0.164 & 0.218 & 0.221 & 0.238 & 0.284 \\
KCNJ2-f & 0.240 & 0.040 & 0.102 & 0.163 & 0.178 & 0.203 & 0.211 & 0.220 & 0.221 \\
CALM1 & 0.243 & 0.006 & 0.043 & 0.048 & 0.053 & 0.090 & 0.086 & 0.116 & 0.116 \\
HECD1 & 0.251 & 0.460 & 0.578 & 0.595 & 0.597 & 0.611 & 0.615 & 0.614 & 0.605 \\
Q8WTC7 & 0.251 & 0.092 & 0.186 & 0.249 & 0.262 & 0.281 & 0.301 & 0.294 & 0.308 \\
Q6WV12 & 0.257 & 0.160 & 0.284 & 0.303 & 0.322 & 0.357 & 0.361 & 0.366 & 0.356 \\
GCN4 & 0.260 & 0.250 & 0.391 & 0.433 & 0.422 & 0.424 & 0.441 & 0.442 & 0.445 \\
KCNE1-e & 0.261 & 0.162 & 0.293 & 0.350 & 0.388 & 0.433 & 0.451 & 0.470 & 0.485 \\
NCAP & 0.290 & 0.074 & 0.159 & 0.195 & 0.226 & 0.239 & 0.265 & 0.274 & 0.294 \\
\bibbottomrule
\end{tabular*}
\end{table}

\subsection{Selected-coordinate visualizations}
\begin{figure}[!htbp]
\centering
\includegraphics[width=7in]{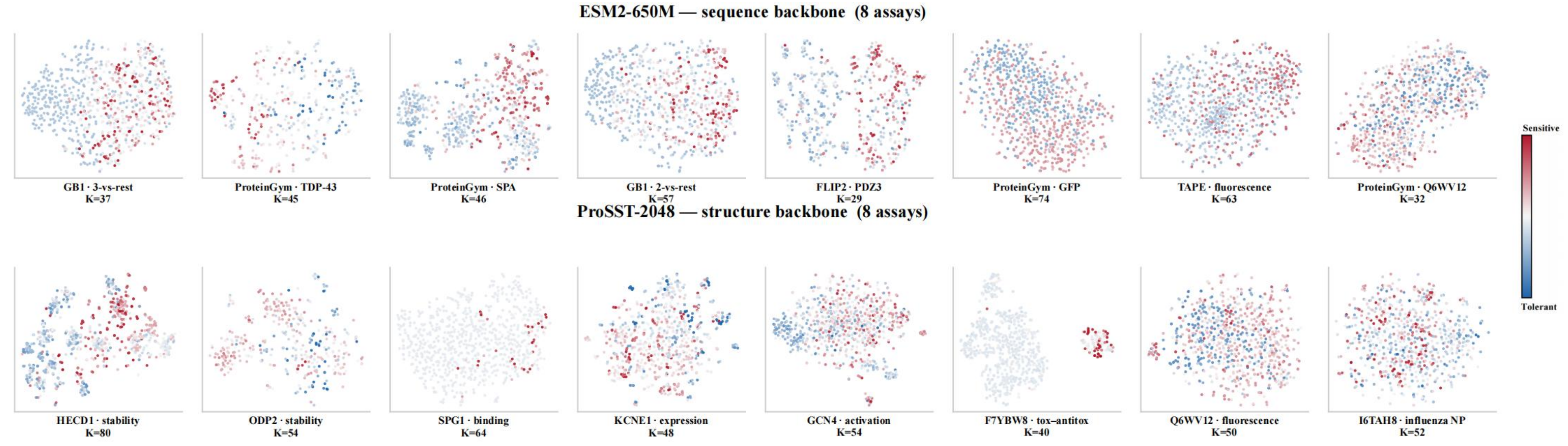}
\caption{\textbf{Embeddings of selected coordinates across assays.}
t-SNE projections of unseen variants using only the selected coordinates
for eight ESM2 settings (top row, including two GB1 splits) and eight ProSST assays (bottom row). Each point is
one variant, color denotes the measured assay value from tolerant to
sensitive, and $K$ is the selected subset size. We used these projections solely for visualization.}
\label{fig:supptsne}

\end{figure}

\Cref{fig:supptsne} gives a qualitative view of selected-coordinate
geometry across sequence- and structure-based PLMs. Some assays show smooth
outcome gradients, while others show a more diffuse distribution of outcomes.

\subsection{Dense mutational maps}
\begin{figure}[!htbp]
\centering
\includegraphics[width=7in]{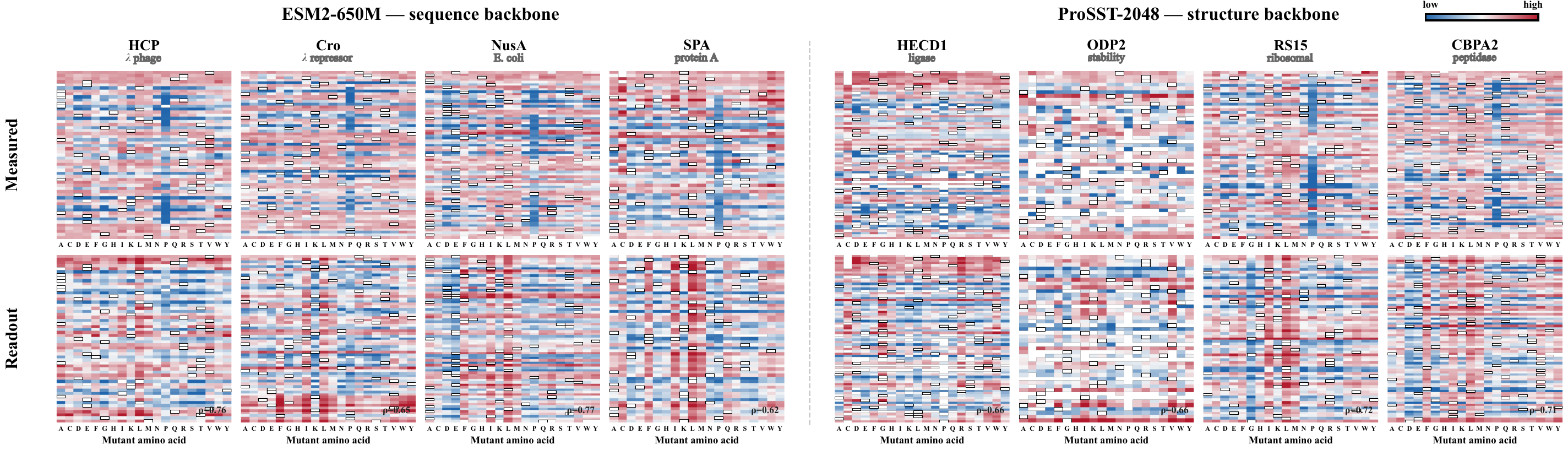}
\caption{\textbf{Residue-by-amino-acid mutational maps.}
Measured effects (top) and readout scores (bottom) for four ESM2
proteins (left) and four ProSST proteins (right). Each cell represents a
residue--amino-acid substitution. From left to right, the signed Spearman
correlations are 0.76, 0.65, 0.77, 0.62, 0.66, 0.66, 0.72 and 0.71.
Rows are positions, columns follow the shared
amino-acid order, and black outlines mark wild-type residues.}
\label{fig:suppdms}

\end{figure}

Residue-level averages combine substitutions with different amino-acid
identities. \Cref{fig:suppdms} retains both axes for the eight proteins with
near-complete single-mutant coverage. Comparing the measured and recovered
maps exposes variation within a position as well as differences between
positions. The map-level correlations summarize agreement within each of
these eight proteins.

\subsection{Separation of measured outcomes}
\begin{figure}[!htbp]
\centering
\includegraphics[width=7in]{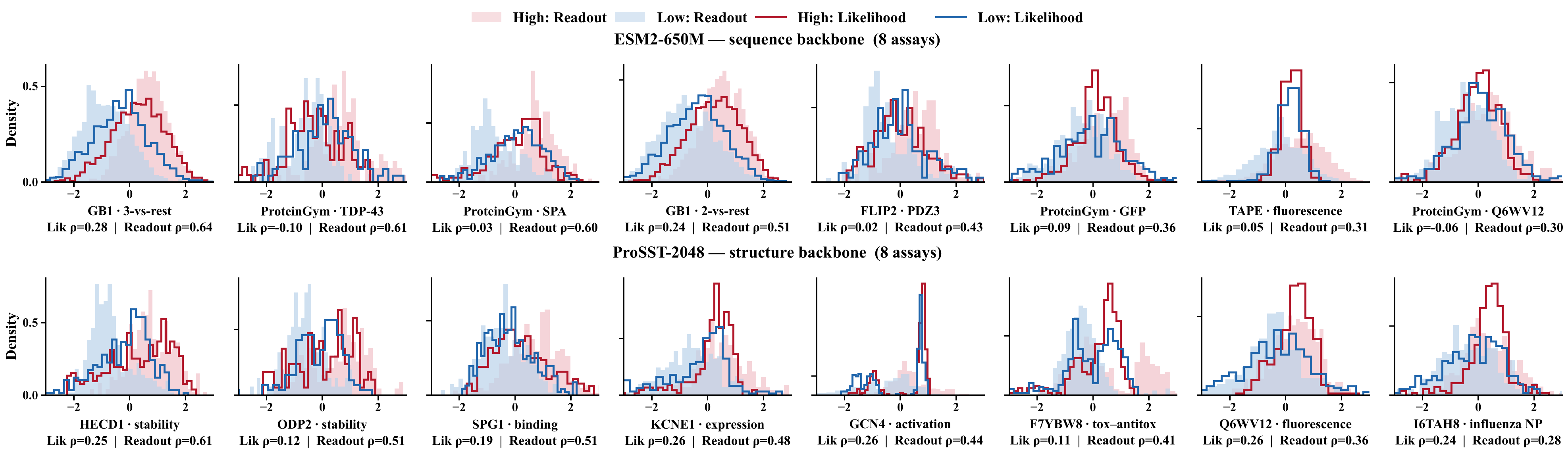}
\caption{\textbf{Separation of measured variant effects.}
Score distributions for held-out high- and low-outcome variants across eight
ESM2 settings (top row, including two GB1 splits) and eight ProSST assays (bottom row). Filled curves show readout scores and outlines show likelihood scores. Less overlap indicates better separation of the two groups. Correlations are shown for likelihood followed by the readout.}
\label{fig:suppoutcomes}

\end{figure}

\Cref{fig:suppoutcomes} compares score distributions for held-out variants
grouped by high or low measured outcome for visualization. The readout uses
the original assay rankings.

\section{Layer sensitivity and external comparisons}
\label{sec:suppfurther}
\subsection{Sensitivity to representation depth}
The terminal ESM2 layer L33 ranked first on 79 of 100 validation splits. Its test score was 0.355, compared with 0.351 for L32, the highest-scoring nonterminal layer. ProSST L11 ranked first on 88 splits (\cref{tab:layer-sensitivity}).

\subsection{Published predictors as an external reference}
\Cref{tab:pg-recovery} compares the full-reference readout with published scores for the same eight ESM2 and 16 ProSST assays. The published predictors differ in their training resources and supervision.
\begin{table}[!htbp]
\caption{\textbf{Validation and test performance by representation layer.} Each row shows a layer that ranked first on at least one of 100 training splits. Test scores come from the separate layer comparison. Bold indicates the fixed layer used in the main analysis. The dash indicates that no test score was reported for ProSST L6.}
\label{tab:layer-sensitivity}
\centering
\tabstyle
\fontsize{8.5bp}{11.5bp}\selectfont
\renewcommand{\arraystretch}{1.13}
\begin{tabular*}{\linewidth}{@{\extracolsep{\fill}}lrrrr@{}}
\bibtoprule
Backbone & Layer & Top-ranked splits (of 100) & Validation $\spr$ & Test $\spr$ \\
\bibmidrule
ESM2 & L31 & 4 & 0.445 & 0.335 \\
ESM2 & \textbf{L32} & 17 & 0.451 & 0.351 \\
ESM2 & L33 & 79 & 0.454 & 0.355 \\
\bibmidrule
ProSST & L5 & 8 & 0.303 & 0.306 \\
ProSST & L6 & 1 & 0.299 & --- \\
ProSST & L10 & 3 & 0.305 & 0.315 \\
ProSST & \textbf{L11} & 88 & 0.317 & 0.326 \\
\bibbottomrule
\end{tabular*}

\par\vspace{14pt}
\caption{\textbf{Published predictors and recovered signal.} Results use the eight-assay ESM2 ($|\spr|\leq0.15$) and 16-assay ProSST ($|\spr|\leq0.30$) ProteinGym panels. Published methods follow their original protocols. Our readout uses all reference labels. Spike-e.\ and Spike-b.\ are spike RBD expression and ACE2 binding, KCNJ2-f.\ is a function assay, and KCNE1 an expression assay.}
\label{tab:pg-recovery}
\centering
\tabstyle
\fontsize{8.5bp}{11.5bp}\selectfont
\renewcommand{\arraystretch}{1.13}
\setlength{\tabcolsep}{4.5pt}
\begin{tabularx}{\linewidth}{c*{9}{Y}}
\bibtoprule
\multicolumn{10}{l}{\textit{\textbf{ESM2-650M: sequence-only references}}} \\
Method & GFP & D7PM05 & Q6WV12 & Q8WTC7 & SPA & Spike-e. & Spike-b. & TADBP & Mean \\
\bibmidrule
ESM2 Likelihood & 0.086 & $-0.003$ & $-0.058$ & $-0.017$ & 0.026 & $-0.036$ & 0.014 & $-0.101$ & $-0.011$ \\
ESM-1b & 0.524 & 0.439 & 0.242 & 0.223 & 0.393 & 0.050 & $-0.002$ & 0.013 & 0.235 \\
ESM-C-600M & 0.130 & 0.054 & $-0.007$ & $-0.037$ & 0.004 & 0.010 & $-0.036$ & 0.086 & 0.026 \\
ProGen3-3B & 0.632 & 0.142 & 0.002 & 0.247 & 0.067 & 0.372 & 0.334 & 0.034 & 0.229 \\
\bibmidrule
\rowours Our readout & 0.361 & 0.250 & 0.304 & 0.264 & 0.601 & 0.169 & 0.243 & 0.614 & 0.351 \\
\end{tabularx}

\begin{tabularx}{\linewidth}{c*{9}{Y}}
\bibtoprule
\multicolumn{10}{l}{\textit{\textbf{ProSST-2048: structure- and MSA-based references (assays 1--8)}}} \\
Method & A0A1I9 & F7YBW8 & ODP2 & CALM1 & MK01 & KCNJ2-f. & GCN4 & SPG1 & Mean \\
\bibmidrule
ProSST Likelihood & 0.147 & 0.107 & 0.124 & 0.243 & 0.166 & 0.240 & 0.260 & 0.191 & 0.185 \\
ProSST ($K{=}4096$) & 0.182 & 0.429 & 0.339 & 0.238 & 0.165 & 0.194 & 0.221 & 0.310 & 0.260 \\
TranceptEVE-L & 0.075 & 0.444 & 0.290 & 0.246 & 0.202 & 0.335 & 0.274 & 0.027 & 0.237 \\
\bibmidrule
\rowours Our readout & 0.160 & 0.407 & 0.513 & 0.116 & 0.175 & 0.221 & 0.445 & 0.507 & 0.318 \\
\end{tabularx}

\begin{tabularx}{\linewidth}{c*{9}{Y}}
\bibtoprule
\multicolumn{10}{l}{\textit{\textbf{ProSST-2048: structure- and MSA-based references (assays 9--16)}}} \\
Method & TPK1 & ENVZ & HECD1 & Q6WV12 & I6TAH8 & Q8WTC7 & NCAP & KCNE1 & Mean \\
\bibmidrule
ProSST Likelihood & 0.233 & 0.238 & 0.251 & 0.257 & 0.236 & 0.251 & 0.290 & 0.261 & 0.252 \\
ProSST ($K{=}4096$) & 0.309 & 0.232 & 0.361 & 0.466 & 0.260 & 0.475 & 0.267 & 0.260 & 0.329 \\
TranceptEVE-L & 0.277 & 0.199 & 0.359 & 0.324 & 0.401 & 0.345 & 0.441 & 0.121 & 0.308 \\
\bibmidrule
\rowours Our readout & 0.164 & 0.284 & 0.605 & 0.356 & 0.280 & 0.308 & 0.294 & 0.485 & 0.347 \\
\bibbottomrule
\end{tabularx}

\end{table}

\FloatBarrier

\section{Functional-site enrichment}

\begin{figure}[!htbp]
\centering
\includegraphics[width=4.45in]{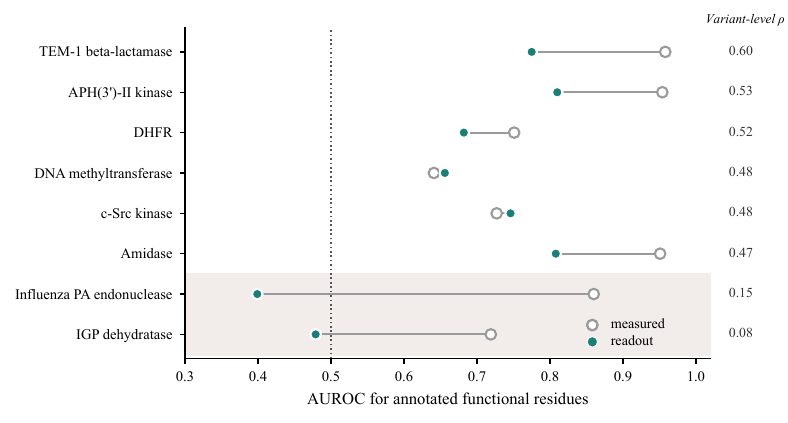}
\caption{\textbf{Enrichment of annotated functional sites in eight assays.} Open and filled circles show AUROCs for measured and predicted residue sensitivities, respectively. The dotted line marks chance performance (0.5). Rows are ordered by the variant-level Spearman correlation shown at right, rounded to two decimal places. Shading marks the two lowest correlations.}
\label{fig:sites}
\end{figure}

We compared ESM2 residue rankings with UniProt annotations for active sites, binding sites and metal-binding residues in eight ProteinGym assays (\cref{fig:sites}). For the six assays with the highest variant-level correlations (0.47--0.60), the area under the receiver operating characteristic curve (AUROC) ranged from 0.656 to 0.810 for the readout and from 0.641 to 0.958 for measured sensitivity.

For influenza PA endonuclease ($\spr=0.150$), site AUROCs were 0.399 for the readout and 0.860 for measured sensitivity. For IGP dehydratase ($\spr=0.081$), the corresponding AUROCs were 0.479 and 0.719. Across the eight assays, the rank correlation between variant-level $\spr$ and site AUROC was 0.62.

\FloatBarrier
\section{Recovery across likelihood regimes}

\begin{figure}[!htbp]
\centering
\includegraphics[width=4.65in]{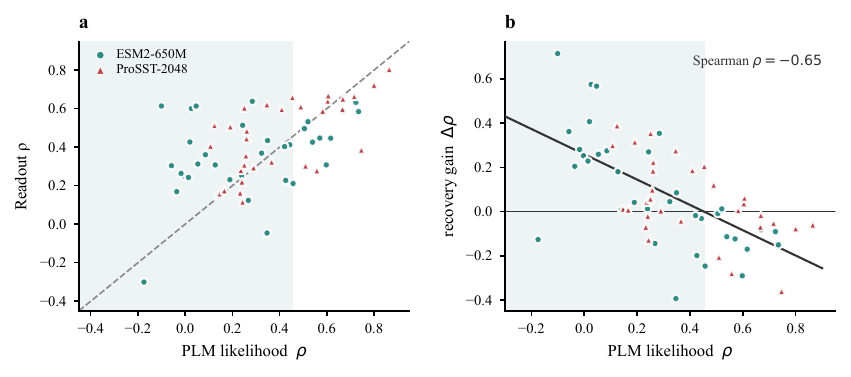}
\caption{\textbf{Recovery gain across observed likelihood correlations.} Both scores are applied to 67 backbone--assay settings, with ESM2 in teal and ProSST in red. \textbf{a}, readout correlation against likelihood correlation, with the dashed identity line. \textbf{b}, the difference between the two correlations against likelihood, with a descriptive least-squares fit. The shaded area extends to the fitted zero-gain crossing.}
\label{fig:scope-sweep}
\end{figure}

The readout yielded a higher correlation than likelihood in 40 of the 67 settings (\cref{fig:scope-sweep}). The rank correlation between baseline performance and gain was $-0.65$. The baseline correlation enters both axes because we subtract it from the readout correlation to calculate gain. The descriptive least-squares fit crossed zero near a likelihood correlation of $\spr=0.45$. Mean gain was $+0.147$ in the 44 settings below this crossing and $-0.085$ in the 23 above it.

\FloatBarrier

\section{Use of AI-assisted technologies}
The authors used generative AI tools, including ChatGPT and Codex, to edit English prose, organize the manuscript, prepare figure labels and check the consistency of numerical summaries across figures and tables. These checks used existing results and did not generate new experimental measurements.

\end{document}